# Reconfigurable Beam-Steering Antenna Enabled by a Plasma Metasurface

Mohammad G.H. Alijani, Mirko Barbuto, *Senior Member, IEEE*, Alessio Monti, *Senior Member, IEEE*, Stefano Vellucci, *Member, IEEE,* Federica Di Bartolomeo, Tonino Giagnacovo, Roberto Filippone, Alessio Di Iorio, Filippo Capelli, Matteo Gherardi, Alessandro Toscano, Filiberto Bilotti, *Fellow, IEEE*

***Abstract*— A reconfigurable beam-steering antenna based on a two-element transmissive plasma phase-gradient aperture is proposed and experimentally demonstrated. The plasma tubes function as tunable meta-elements whose effective complex permittivity follows a Drude-type dispersion and is dynamically controlled through the plasma frequency, enabling continuous transmission-phase tuning and reconfigurable spatial phase gradients without modifying the physical antenna geometry or employing embedded semiconductor components. Full-wave simulations of single- and dual-tube unit cells establish the relationship between plasma frequency, phase contrast, and beam deflection, with the steering mechanism interpreted using generalized Snell’s law. An optimized WR-90-fed aperture operating at 10 GHz is experimentally implemented, demonstrating continuous and bidirectional beam steering through selective ionization of adjacent plasma tubes. Both simulations and measurements show impedance matching better than -10 dB over the operating band, while the measured antenna gain ranges from approximately 8 to 10 dBi. Switching between the ON/OFF and OFF/ON plasma states reverses the steering direction while preserving the antenna geometry. In addition, a comprehensive sensitivity analysis quantifies the effects of collisional damping, gas pressure, and radial electron-density nonuniformity on phase-gradient formation, steering range, and radiation efficiency. The results demonstrate the feasibility of plasma-state control for continuously reconfigurable and bidirectional beam steering and highlight the fundamental tradeoff between electromagnetic tunability and plasma-induced losses.**

Manuscript received June 15, 2026.

This work has been developed in the frame of the activities of the Project PULSE, funded by the European Innovation Council under the EIC Pathfinder Open 2022 program (protocol number 101099313).

Corresponding author: prof. Alessio Monti (e-mail: alessio.monti@uniroma3.it)

M.G. Alijani, M. Barbuto, A. Monti, A. Toscano, and F. Bilotti are with the Department of Industrial, Electronic and Mechanical Engineering, Roma Tre University, 00146 Rome, Italy.

S. Vellucci is with the Department of Engineering, Niccolò Cusano University, 00166 Rome, Italy.

F.D. Bartolomeo, T. Giagnacovo, R. Filippone and A.D. Iorio are with Alma Sistemi srl, Via Giacomo Peroni 402, 00131, Rome, Italy.

F. Capelli is with AlmaPlasma srl, Via Terracini 24, Bologna, 40131, Italy.

M. Gherardi is with Alma Mater Studorium – Università di Bologna, Industrial Engineering Department, Viale del Risorgimento 2, Bologna, 40136, Italy.

## I. Introduction

Tunable metasurfaces, realized as planar assemblies of deeply subwavelength and ultra-thin elements, are redefining electromagnetic wave control by enabling on-demand reconfiguration of wave behavior beyond the limits of natural materials. Through carefully engineered unit cells that support coordinated electric and magnetic responses, these structures provide dynamic manipulation of transmitted and reflected waves, including beam steering, wavefront shaping, polarization control, frequency selectivity, impedance matching, absorption regulation, and non-specular reflection. Among the various implementations, phase-gradient metasurfaces stand out for their spatially varying and locally aperiodic designs, which enable advanced wavefront engineering, such as beam deflection and focusing, by discretizing continuous phase or impedance profiles. Unlike metagratings, where a single scatterer per unit cell is optimized to channel energy into a specific diffraction order, gradient metasurfaces rely on distributed phase modulation to achieve anomalous reflection or refraction, making them key building blocks for next-generation wireless communication systems, radar platforms, and high-precision sensing and imaging technologies [1-4].

Traditional approaches for realizing tunable metasurfaces typically rely on integrating lumped electronic components—such as varactor diodes, PIN diodes, or MEMS actuators—directly into the metasurface architecture [5-9]. Although effective in many practical scenarios, these solutions introduce several important limitations and are not suitable for all applications. In particular, the associated biasing and control networks must be carefully engineered to avoid undesired coupling with the incident electromagnetic field, which significantly complicates the design. Moreover, such components often exhibit limited power-handling capability, restricting their use in high-power or harsh electromagnetic environments. Scalability toward electrically large apertures or very high frequencies also becomes challenging. In addition, many of these tuning mechanisms operate in a discrete or stepwise manner, making smooth and continuous control of the metasurface response difficult. Consequently, the achievable spatial resolution of tunability across large apertures is inherently constrained.

In light of these limitations, recent research has increasingly explored alternative tuning strategies based on modifying the intrinsic electromagnetic properties of the materials themselves, rather than altering the metasurface geometry or embedding lumped electronics [10-14]. In this paradigm, the response of each meta-atom is adjusted through the controlled variation of its effective permittivity. Among the candidate materials, low-temperature plasma discharges have emerged as a particularly promising platform. Plasma is inherently reconfigurable: its electrical properties can be rapidly tuned by varying the free-electron density through external excitation, enabling dynamic control of wave–matter interaction without introducing additional solid-state components [15-19].

From an electromagnetic perspective, plasma can be described by a Drude-type dispersive model, with its response strongly dependent on frequency and excitation conditions. Depending on these parameters, it may exhibit dielectric-like, metal-like or intermediate behavior. This wide tunability has enabled plasma-based implementations in several electromagnetic systems, including tunable absorbers, high-power protection devices, reflectarrays, frequency-selective structures, and plasma antennas and lenses [20-27]. A key advantage of plasma-based solutions is the possibility of real-time reconfiguration without mechanically or structurally modifying the device, which is typically difficult to achieve with conventional materials.

Building upon this material-level tunability, plasma tubes have recently been proposed as elementary reconfigurable inclusions for metasurface architectures. These gas-filled cylindrical structures can be selectively ionized through external excitation circuits, thereby dynamically controlling their effective electromagnetic response. At microwave frequencies, plasma tubes can operate as switchable or continuously tunable insulating or conducting elements. Theoretical and numerical investigations have demonstrated that, under suitable excitation conditions, they can exhibit effective negative permittivity, enabling their integration into Huygens-type metasurfaces and metagratings for phase manipulation, beam steering, and adaptive focusing applications [28-32].

Despite these promising developments, experimental validation remains comparatively limited. While large-scale and spatially uniform plasma systems have been extensively investigated, only a small number of studies report systematic experimental characterization of plasma elements directly embedded within metasurface configurations. Most available results are based primarily on analytical approximations or numerical simulations. The scarcity of experimental data can be attributed to the multiphysics nature of the problem, which involves the strong coupling between charged-particle dynamics, electromagnetic fields, and, in some cases, thermal and fluid phenomena. It is further compounded by the need for advanced engineering of plasma diagnostics and ignition systems, which are essential for achieving stable and repeatable operating conditions.

In this work, a reconfigurable-beam antenna based on a plasma transmissive metasurface is proposed, designed, and experimentally validated. The beam reconfigurability is achieved through electron-density modulation in a plasma discharge, which replaces conventional semiconductor-based tuning elements with pressure-controlled gas tubes whose effective permittivity is dynamically controlled via the excitation current. This material-level tuning approach enables continuous beam steering without mechanical movement or modification of the antenna geometry.

To accurately describe the electromagnetic behavior of the plasma inclusions, a modeling framework based on the Drude dispersion model is developed, incorporating a multilayer non-uniform representation to account for the radial variation of electron density. The phase response of a single plasma tube is first characterized, followed by a unit-cell analysis demonstrating that controllable phase gradients can be generated through selective excitation of adjacent tubes. The beam-steering mechanism is then analytically interpreted using generalized Snell’s law, directly linking the steering angle to plasma-frequency modulation.

A practical antenna prototype integrating the plasma metasurface with an open-ended waveguide is subsequently designed under realistic geometrical and fabrication constraints. Full-wave simulations are performed to optimize the tube spacing and aperture configuration. The fabricated prototype is experimentally characterized in terms of reflection coefficient, radiation pattern, beam direction, and gain under different plasma excitation states. Finally, a systematic sensitivity analysis evaluates the impact of plasma losses—associated with gas pressure and collision frequency—on phase contrast, steering range, impedance matching, and radiation efficiency, highlighting the fundamental trade-off between tunability and dissipative effects. The results confirm the feasibility of plasma-based metasurface antennas for high-power and adaptive microwave applications.

Compared with our previous plasma-based metagrating studies [29], [31], the present work addresses a different architecture and provides antenna-level experimental validation. Rather than exploiting discrete diffraction states, the proposed structure employs a transmissive plasma metasurface integrated with an open-ended WR-90 waveguide, in which the plasma state controls the transmission-phase gradient and hence the beam direction. The main contribution of this work is the experimental demonstration of tunable and bidirectional beam steering in a fixed-geometry plasma-based antenna, together with the characterization of its impedance matching, radiation patterns, and gain.

## II. THEORY AND DESIGN

This section is organized as follows. Section 2.1 introduces the electromagnetic modeling of a single multilayer plasma tube, which serves as the fundamental tunable element of the metasurface. Section 2.2 investigates the response of a homogeneous metasurface whose unit cell consists of the single plasma tube described previously. Finally, Section 2.3 examines a non-uniform metasurface configuration obtained by combining two adjacent plasma tubes characterized by different plasma frequencies, corresponding to different ionization levels.

### *A. Electromagnetic Modeling of a Multilayer Core–Shell Plasma Tube*

The study investigates both measured and simulated responses of a particular plasma tube design, which is adopted as a benchmark structure for the use in tunable metasurface applications, as illustrated in Fig. 1. The prototype is a cylindrical glass enclosure containing gas at a pressure of 5 mbar (3.75 Torr) illuminated by a normally-incident external plane wave with frequency $f_0$. Its geometry is defined by a $0.07\lambda_0$ inner radius, a $0.03\lambda_0$ glass thickness, and an overall length of $2.5\lambda_0$, being $\lambda_0$ the wavelength at the operation frequency.

A widely accepted approach for modeling how plasma interacts with electromagnetic fields is to use the Drude framework, which treats the plasma as a dispersive medium composed of free electrons with intrinsic energy dissipation. Within this theoretical description, the dielectric function of the plasma is expressed based on the assumptions of the Drude formulation [33]:

$$\varepsilon_p(\omega) = \varepsilon_0 \left( 1 - \frac{\omega_p^2}{\omega(\omega + \mathrm{j}\nu)} \right) \tag{1}$$

In Eq. (1), $\omega$ denotes the angular frequency of the incident electromagnetic radiation, $\omega_{\mathrm{p}}$ represents the characteristic plasma angular frequency, and $\upsilon$ corresponds to the angular rate of electron collisions. The constant $\varepsilon_0$ refers to the permittivity of free space, while $j$ indicates the imaginary unit. Under these definitions, the dielectric response of the plasma takes the form of a complex quantity that varies with frequency, capturing both wave transmission and energy loss within the medium. The coefficients $\omega_{\mathrm{p}}$ and $\upsilon$ are directly associated with the intrinsic plasma characteristics.

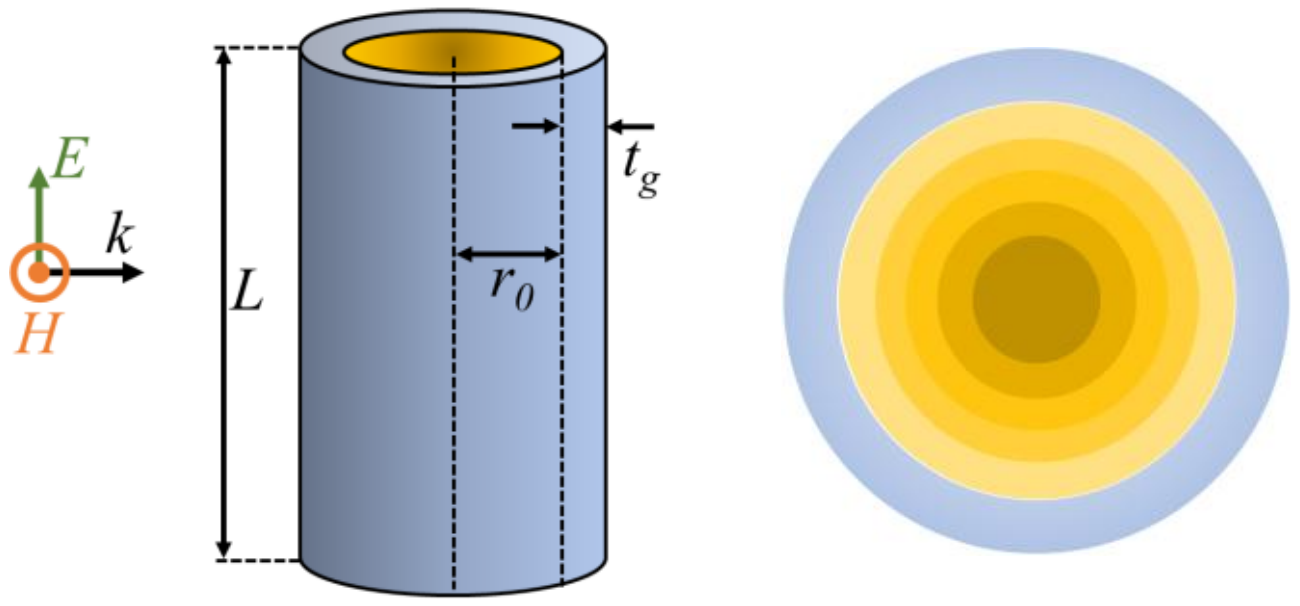

(a) (b)

Fig. 1. Configuration of the single core-shell plasma tube; a) side view, b) top view, in which it is shown the 5-layer radially non-uniform plasma model.

As depicted in Fig. 1(b), the plasma column is modeled through a multilayer approach consisting of five concentric cylindrical regions. Each layer is described using the Drude model introduced above, with the plasma parameters varying radially to account for the non-uniform electron-density distribution within the discharge. Following the physical modeling approach reported in [34], and consistent with a commonly adopted approximation for non-uniform cylindrical plasma columns, the plasma frequency is assumed to exhibit a parabolic radial distribution, with its maximum value at the center of the plasma column and progressively lower values toward the outer radius. The five-layer representation is obtained by discretizing this continuous radial profile into concentric regions, each assigned a corresponding plasma frequency and dielectric permittivity. The maximum plasma frequency is used as the primary tuning parameter, while the plasma-frequency values of the remaining layers are determined according to the prescribed radial distribution. This approach provides a physically motivated approximation of the radial non-uniformity of the discharge while maintaining a tractable electromagnetic model.

### *B. Homogeneous Metasurface Unit Cell Based on a Single Plasma Tube*

To validate the use of the studied plasma tubes as adjustable components in reconfigurable metasurface architectures, a numerical modeling approach was applied to the experimental scenario addressed in this study. A periodic unit-cell simulation was performed in CST Microwave Studio to characterize the electromagnetic response in free space of an array composed of plasma tubes [27]. The unit cell comprises a single plasma column that is infinitely replicated with a lattice spacing $p$, as illustrated in Fig. 2(a). More details about the simulation setup used can be found in [19, 28].

The plasma medium within the tube is represented as a vertically stratified structure consisting of five distinct dispersive layers, each governed by a Drude-type model. The plasma frequency of the innermost layer, $f_p$, is treated as the primary tunable parameter. As discussed in the previous Section, the plasma frequencies of the surrounding layers are parametrically defined as functions of $f_p$, ensuring that any variation in the central layer automatically modifies the entire radial profile. For transverse magnetic (TM) excitation, both the transmission magnitude and phase were computed over the frequency range of interest, assuming a single-layer periodic arrangement with a lattice constant of $p/\lambda=0.7$.

Fig. 2(b) and Fig. 2(c) summarize the simulated transmission characteristics, showing how the amplitude and phase of the transmission coefficient vary with the operating frequency and the plasma frequency. For a given operating frequency, increasing $f_p$ leads to a pronounced shift in the transmitted phase, which clearly demonstrates the controllable electromagnetic behavior of the plasma tube. This confirms its potential role as an actively tunable meta-element in programmable metasurface platforms. It is worth mentioning that, although the present study considers a single periodic layer, and further phase tunability or transmission enhancement could be achieved through stacked configurations or refined unit-cell geometries, the obtained phase range is sufficient for the beam-steering application targeted in this work, as will be shown in the following sections.

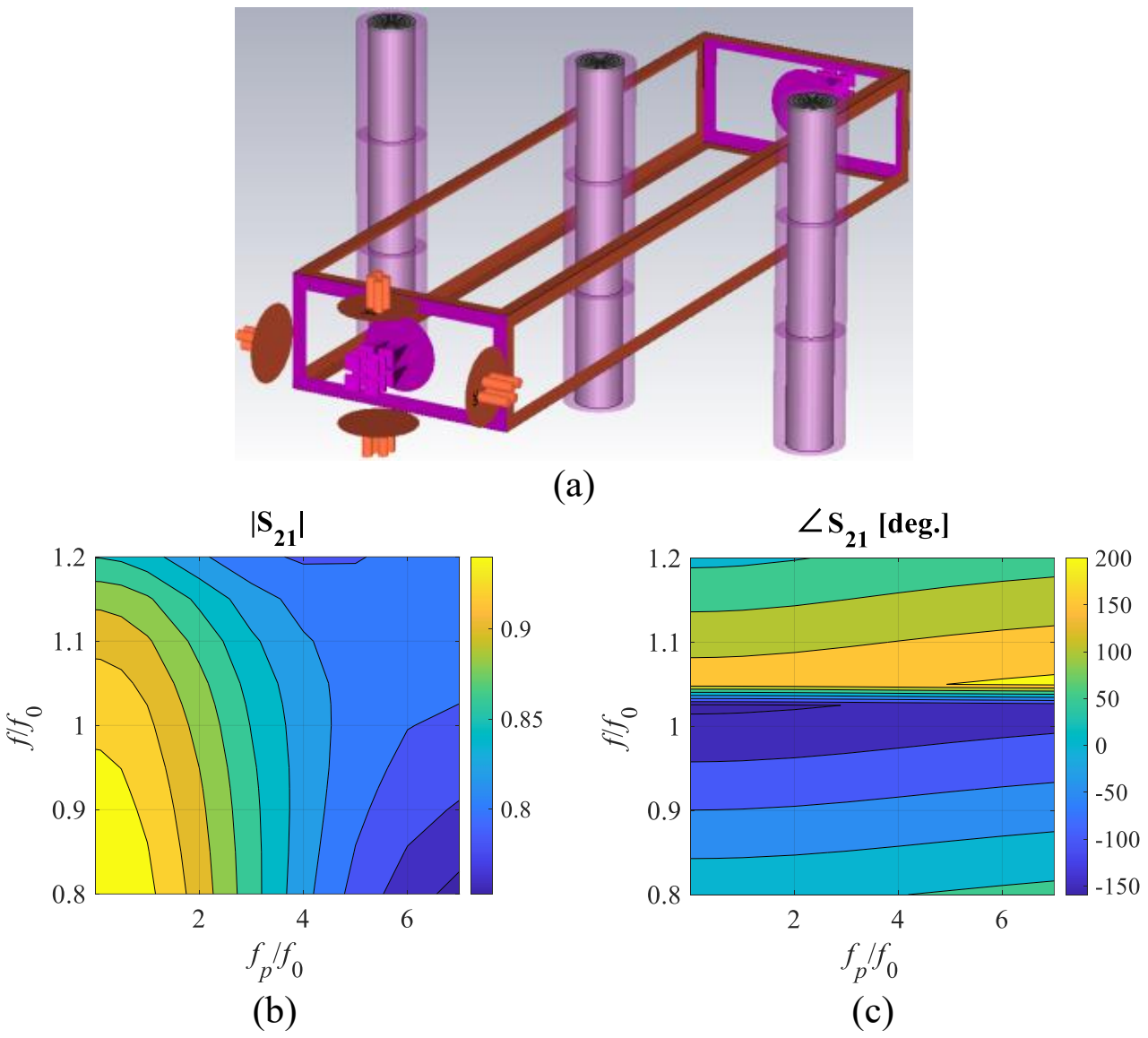

Fig. 2. (a) Schematic of the periodic unit-cell configuration containing a plasma tube, implemented in CST Microwave Studio using periodic boundary conditions. (b) Numerically obtained transmission magnitude, and (c) phase variation [deg.] for TM excitation, plotted as functions of frequency and plasma frequency.

### *C. Non-Uniform Metasurface Based on Plasma Tubes with Different Ionization Levels*

The unit cell of the gradient metasurface, shown in Fig. 3(a), consists of two adjacent core-shell plasma tubes with spacing $d=\lambda_0/3$. In the general case, tubes may have different plasma properties ($f_{p1} \neq f_{p2}$). According to Fig. 2(c), when two adjacent tubes have different ionization levels ($f_{p1} \neq f_{p2}$), the transmitted wave experiences different phase delays through the two elements, producing a transverse phase difference $\Delta\varphi$ between them. The maximum achievable phase contrast occurs when the two tubes operate at the extreme ends of the tuning range. In practice, this condition corresponds to one tube being fully non-ionized ($f_p = 0$) while the other is ignited and driven to the highest attainable plasma frequency. Under this configuration, the difference between the corresponding transmission phases in Fig. 2(c) reaches its largest value, thereby maximizing the phase gradient imposed across the unit cell. For this reason, the analysis in the following sections assumes the configuration $f_{p1} = f_p$ and $f_{p2} = 0$. The main lobe direction of the unit cell can be calculated using the generalized Snell’s law [35]. In our case, as evident from Fig. 2(b), the magnitude of the transmission coefficient remains higher than 0.8 throughout the investigated frequency range of 8-12 GHz, for the considered plasma-frequency range of 0-$7 \times f_0$ (with $f_0=10$ GHz). This high transmission level indicates that a substantial portion of the incident electromagnetic wave is transmitted through the plasma tube. Therefore, within the 8-12 GHz investigated frequency range, the reflected component is sufficiently small to support the phase-gradient-based analysis of the transmissive metasurface. Accordingly, the beam-steering behavior discussed in the following sections is evaluated within this frequency range.

For an incident wave impinging normally on the metasurface, the incident angle is defined as $\theta_i=0^o$, where the angle is measured with respect to the surface normal. Assuming a vacuum surrounding medium, the transmitted (refracted) angle ($\theta_t$) can be expressed as:

$$\theta_t = \sin^{-1}\left(\frac{\lambda_0}{2\pi}\frac{d\varphi}{dx}\right) \tag{2}$$

where $\mathrm{d}\varphi/\mathrm{d}x$ is the tangential phase gradient at the interface. According to Fig. 2(c) and Eq. (2), the refraction angle can be quantitatively correlated with both the incident frequency and the plasma frequency. Equation (2) indicates that the refraction angle is governed by the phase gradient introduced across the structure, which is directly determined by the phase difference between the two tubes. As illustrated in Fig. 3(b), for a fixed operating frequency, the phase difference can be continuously tuned by varying the plasma frequency. This behavior arises because the plasma frequency modifies the effective permittivity of the tubes, thereby altering their propagation constant and the accumulated phase delay. Notably, increasing the plasma frequency enhances the phase contrast between the two tubes, leading to a larger transverse phase gradient. Consequently, the transmitted wavefront experiences stronger deflection, resulting in a wider refraction angle. These results confirm that plasma-frequency modulation provides an efficient and dynamically reconfigurable mechanism for beam steering.

For a metasurface, the spacing between the tubes is much smaller than the wavelength ($d<\lambda_0$). By assuming a one-dimensional problem ($\mathrm{d}\varphi/\mathrm{d}y = \mathrm{d}\varphi/\mathrm{d}z=0$) and considering a transmissive metasurface, the refraction angle can be approximately calculated using Eq. (2) as follows:

$$\theta_t = \sin^{-1}\left(\frac{\lambda_0}{2\pi}\frac{\Delta\varphi}{d}\right) \tag{3}$$

In Fig. 3(c), the variation of the maximum refraction angle with respect to both the plasma frequency ($f_p$) and the tube spacing ($d$) is shown. For fixed tube spacing, increasing the plasma frequency ($f_p$) results in a corresponding increase in the maximum refraction angle. This is because a higher plasma frequency generally shifts the material’s response, allowing for greater modulation of the refractive index and, consequently, more pronounced changes in the angle of refraction.

Additionally, when considering practical limitations in the design of metasurfaces, it is important to note that smaller tube spacings ($d$) tend to lead to higher maximum refraction angles. This is due to the increased sensitivity of the material’s properties to the fine spatial arrangement of the structural elements, which in turn allows for more precise control over the propagation of waves. However, such small spacings may impose fabrication challenges and may be constrained by material properties, which must be taken into account during the design process.

Thus, a careful balance must be struck between achieving large refraction angles and maintaining feasibility in terms of fabrication and material properties. The interplay between tube spacing and plasma frequency plays a crucial role in optimizing the performance of transmissive metasurfaces, and understanding this relationship is key to advancing the design of novel devices based on these metasurfaces.

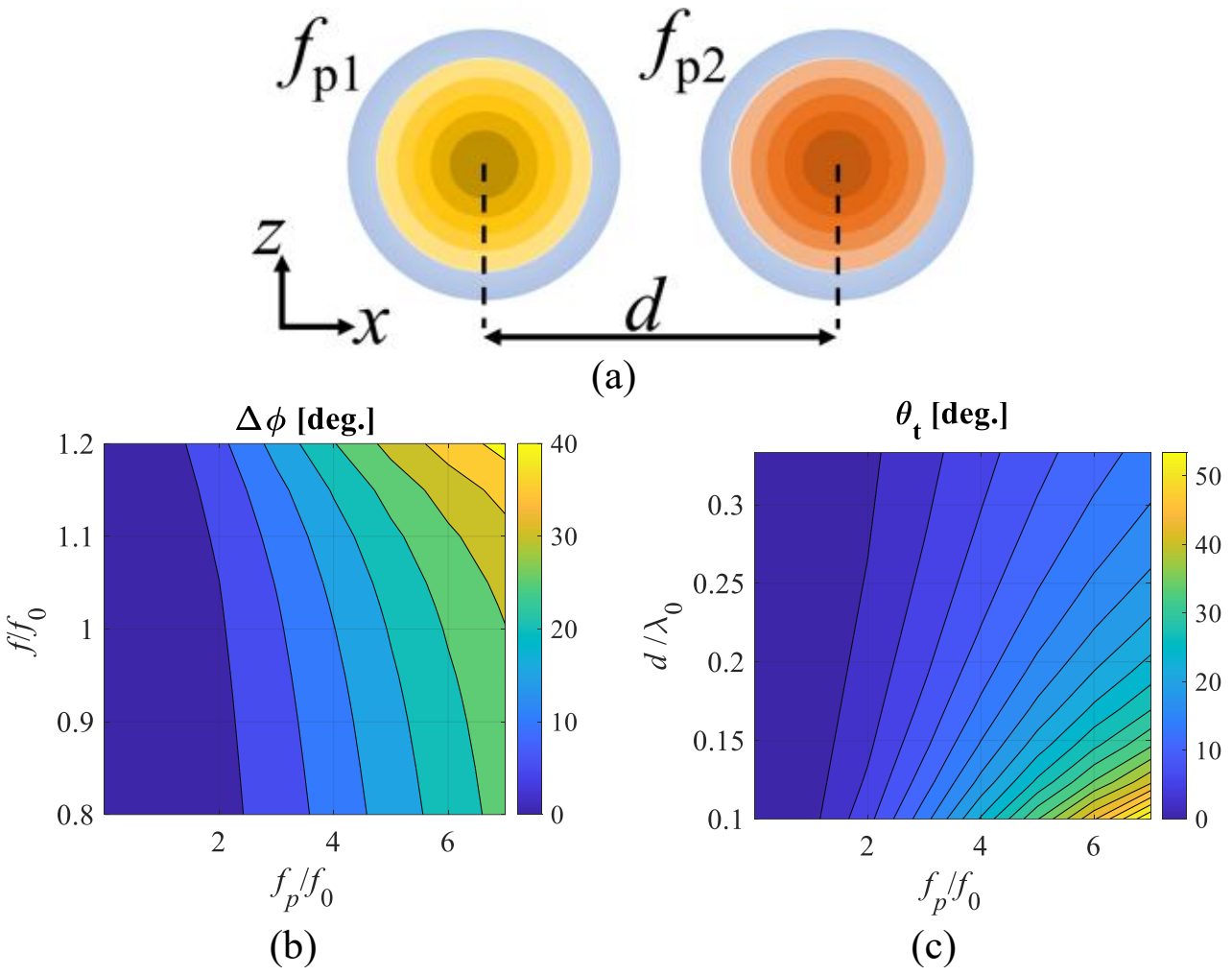

Fig. 3. Schematic of the two-tubes metasurface unit cell. (b) Variation of the phase difference between two tubes (in degrees) versus frequency and plasma frequency; in this case, we assume that only one of the tubes is ignited while the other is off ($f_{p1}=f_p$, $f_{p2}=0$). (c) Refraction direction in degrees calculated through generalized Snell’s law.

## III. RECONFIGURABLE OPEN-ENDED WAVEGUIDE ANTENNA BASED ON A PLASMA-TUBE METASURFACE

Based upon the results shown in Section 2, a reconfigurable antenna based on a plasma-metasurface is proposed. The present prototype consists of two side-by-side plasma tubes and is intended as a proof-of-concept implementation of a reconfigurable plasma phase-gradient aperture. Independent control of the two plasma states establishes a transmission-phase difference across the aperture, which is sufficient to demonstrate the proposed beam-steering mechanism. Extension to larger apertures with multiple independently controlled plasma elements would provide greater flexibility in synthesizing spatial phase profiles, but would also require addressing mutual coupling, excitation complexity, plasma-state synchronization, and element-to-element plasma uniformity.

The structure is shown in Fig. 4, and it consists of an open-ended rectangular waveguide and two side-by-side core-shell plasma tubes positioned in front of its aperture. The center-to-center distance between the two tubes, the center-to-edge distance of the plasma tubes and the waveguide aperture, and the length of the tubes are denoted by $d$, $S$, and $L$, respectively. According to the results discussed above, the geometrical parameters ($d$ and $S$), and the plasma frequency are optimized during the design process. A standard WR-90 adapter with dimensions $W_g$ = 22.86 mm and $H_g$ = 10.16 mm is used as an antenna to guide the incident wave toward the metasurface. The radius of the plasma tubes is $0.07\lambda_0$. Additionally, borosilicate glass, with a dielectric permittivity of 6.0 and a thickness of $0.03\lambda_0$, is used as the container for the gas inside the tubes. Design details, along with simulation and measurement results, will be presented in the next subsections.

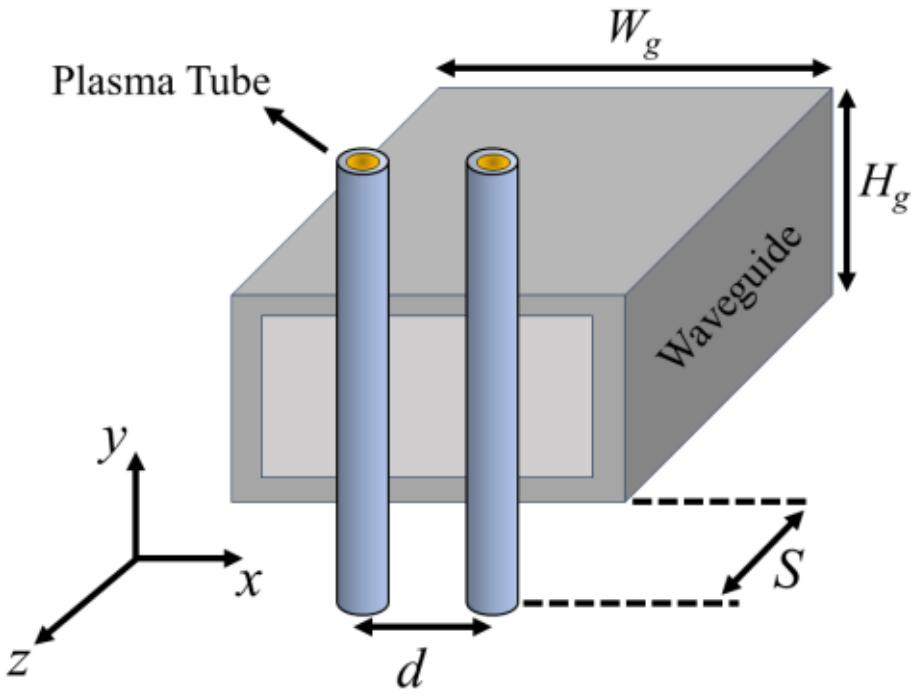

Fig. 4. Schematic of the proposed metasurface with plasma-filled open-ended waveguide tubes.

### *A. Practical Design Limitations*

From a practical standpoint, the minimum value of $d$ is constrained by the physical dimensions of the plasma tubes. Specifically, the center-to-center spacing must satisfy $d>2(r_0+t_g)$. This condition ensures that adjacent tubes do not overlap and that mechanical assembly remains feasible.

On the other hand, to guarantee that the structure operates within the metasurface regime rather than behaving as a sparse array of scatterers, the value of $d$ must remain in the subwavelength range. Therefore, the upper bound of $d$ is approximately $d<\lambda/2$. Maintaining $d$ below half a wavelength suppresses the onset of grating lobes and ensures homogenized electromagnetic behavior. Consequently, the allowable design interval for the tube spacing can be summarized as:

$$2\left(r_0 + t_g\right) < d < \lambda/2 \tag{4}$$

Additionally, the minimum value of spacing between the open-ended waveguide and metasurface $S$, and the tube length $L$ must be determined such that the radiated beam from the primary source is effectively captured and manipulated by the metasurface. To maximize aperture efficiency, the radiated field should remain largely confined within the physical boundaries of the metasurface. Let the half-power beamwidths (HPBW) of the open-ended waveguide source in the E- and H-plane be denoted by $\mathrm{HP}_{\varphi=90}$ and $\mathrm{HP}_{\varphi=0}$, respectively. Assuming the metasurface is positioned at a distance $S$ from the waveguide aperture, the minimum required dimensions along the two principal planes can be approximated using simple geometric considerations to ensure that the main lobe of the incident field is fully intercepted:

$$P = 2S_{\min} \tan\left(HP_{\varphi=0}\right) \tag{5}$$

$$L_{\min} = 2S_{\min} \tan\left(HP_{\varphi=90}\right) \tag{6}$$

where $P$ is the metasurface period. Similarly, the tube length $L$ is selected to provide sufficient interaction length between the electromagnetic wave and the plasma medium, thereby achieving the desired phase compensation and transmission response while maintaining acceptable losses. The value of $P$ is selected based on the design requirements and desired radiation characteristics. Accordingly, the minimum distance between the open-ended waveguide and the metasurface ($S$) is determined using (5). Once the minimum value of $S$ is obtained, the corresponding minimum tube length can be readily calculated from (6). Therefore, these geometrical constraints must be carefully taken into account during the design and optimization process to ensure proper electromagnetic performance and practical feasibility. These geometrical constraints collectively define the feasible design space of the reconfigurable plasma-based metasurface and ensure that both practical fabrication limitations and electromagnetic performance requirements are simultaneously satisfied.

The geometrical parameters were designed at the center frequency $f_0=10$ GHz, corresponding to $\lambda_0=30$ mm. The practical constraints in (4)-(6) were first used to define the feasible design region. With $r_0=0.07\lambda_0$ and $t_g=0.03\lambda_0$, (4) gives $0.20<d/\lambda_0<0.5$. Therefore, the selected value $d/\lambda_0=0.38$, satisfies the spacing constraint. For the present two-tube configuration, the period is taken as $P=d$. Using the H-plane HPBW of $70^o$ in (5), the minimum required spacing is $S_{\min}=2.07$ mm. The selected value $S/\lambda_0=0.17$, corresponding to $S=5.1$ mm, therefore satisfies $S>S_{\min}$. Furthermore, using the E-plane HPBW of $118^o$ in (6), the corresponding minimum tube length is approximately $L_{\min}=6.9$ mm. The implemented plasma tubes have a length of $L=75$ mm, which is substantially larger than the minimum geometrical requirement.

### *B. Simulation Results*

After establishing the feasible design region, a multi-objective optimization method was employed in CST Microwave Studio to optimize the structural parameters. The optimization simultaneously considered the relevant electromagnetic performance requirements, including impedance matching, beam-steering capability, and radiation performance. Parametric simulations were used within the optimization process to evaluate the electromagnetic response of candidate designs. The final optimized geometrical parameters were $\mathrm{d}/\lambda_0 = 0.38$ and $\mathrm{S}/\lambda_0 = 0.17$.

In the simulations, a five-layer plasma model was employed to more accurately represent the dispersive behavior of the plasma medium. To further evaluate the tunability and performance of the proposed metasurface, its behavior was investigated for different plasma frequency values. Fig. 5(a) illustrates the reflection coefficient ($S_{11}$) of the designed structure as a function of normalized frequency for various plasma frequencies. The results indicate that increasing plasma frequency leads to an increase in the magnitude of $S_{11}$. However, in all cases examined, the reflection coefficient remains below -10 dB across the operating band. This confirms good impedance matching between the metasurface and free space. Notably, improved matching performance is observed at lower operating frequencies, demonstrating the effectiveness of the design within the intended frequency range.

Fig. 5(b) shows the simulated beam direction of the designed metasurface as functions of frequency for different values of the plasma frequency. It can be observed that by increasing the plasma frequency, the beam steering angle shifts toward higher values. In general, changing the plasma frequency alters the effective complex permittivity of the excited tube according to the Drude dispersion model. This modifies the propagation constant and therefore the transmission phase through that tube relative to the unexcited one.

The beam angle follows the generalized Snell-type phase-gradient relation: the steering angle is proportional to the transverse phase gradient imposed by the unit cell. As plasma frequency increases, the phase delay contrast between the two tubes increases, producing a larger spatial phase gradient and thus a larger deflection angle. The curves versus frequency are not flat because both plasma permittivity and electrical length are dispersive, so the phase response varies jointly with operating frequency and plasma frequency. This Fig. demonstrates that steering is controlled by material-state tuning rather than geometry change. Electron density (through plasma frequency) acts as the control parameter that continuously shifts the radiation direction, validating the metasurface phase-gradient model used earlier in the design section.

Fig. 5(c) shows the simulated gain versus frequency for the same set of plasma frequencies. Gain variation reflects the combined effects of aperture directivity, transmission efficiency through the plasma tubes, impedance matching, and plasma losses. Because plasma is modeled as a lossy dispersive medium, changing plasma frequency affects not only phase but also absorption and dissipation.

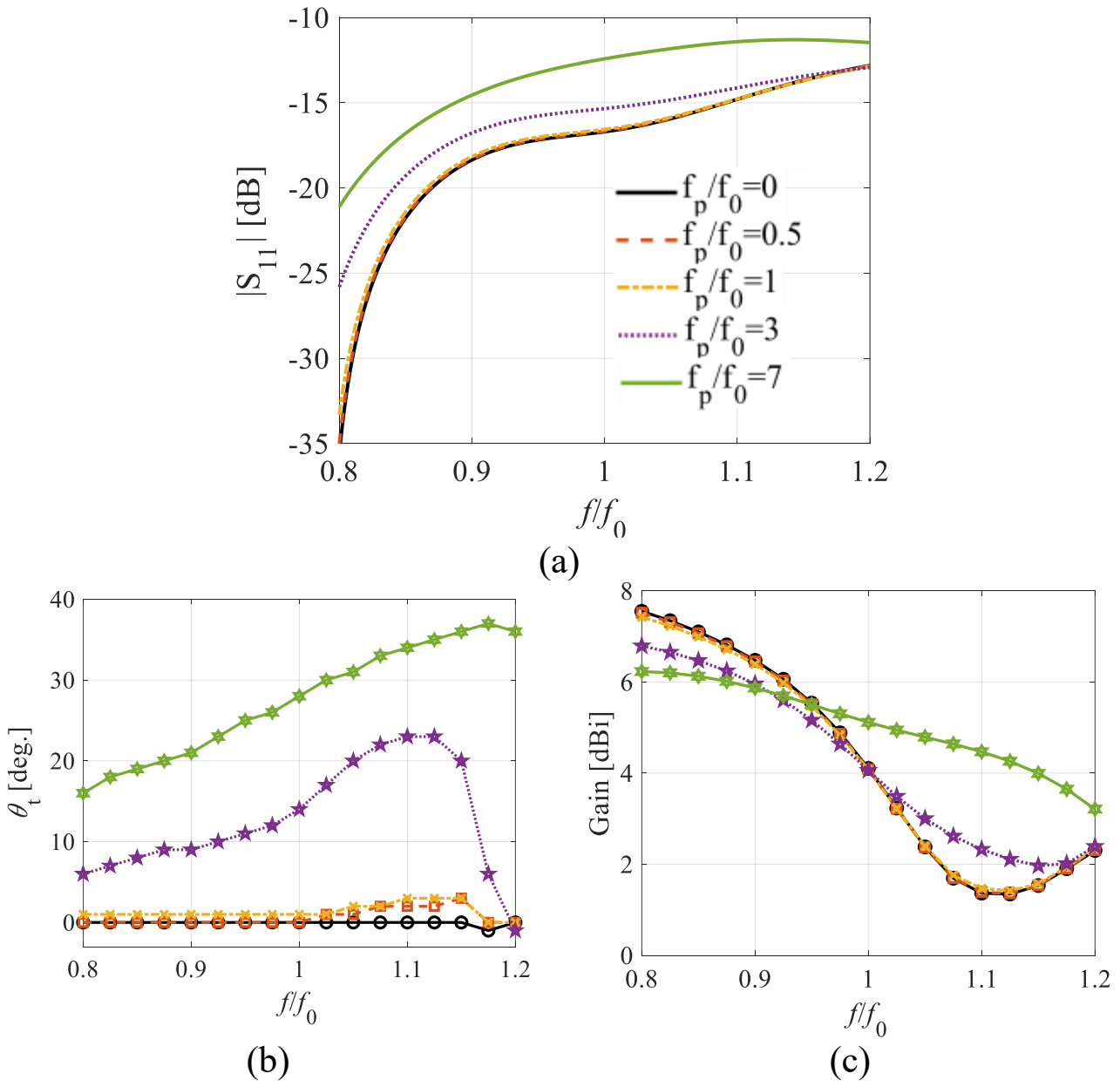

Fig. 5. Simulated parameters of the reconfigurable plasma-based metasurface antenna as a function of frequency for various plasma frequencies (frequency normalized to $f_0$ = 10 GHz): (a) reflection coefficient ($S_{11}$); (b) beam direction; (c) gain.

An increase in plasma frequency enhances the conductor-like behavior of the ionized tube, thereby improving phase control. However, according to the Drude model, this effect may also lead to increased plasma losses and internal attenuation. Therefore, the antenna gain does not exhibit a monotonic relationship with plasma frequency. At certain operating points, higher gain can be achieved when the phase distribution across the aperture promotes more effective constructive interference in the desired beam-steering direction. Conversely, at other operating points, the gain may decrease because of increased plasma losses or a less favorable aperture-field distribution.

Overall, Fig. 5 shows the tradeoff between tunability and efficiency. Plasma tuning expands beam-steering capability, but it simultaneously perturbs radiation efficiency and aperture utilization. Therefore, plasma frequency must be optimized jointly for steering angle and gain, not treated as an independent control variable.

Fig. 6 presents the simulated far-field radiation patterns of the plasma-loaded open-ended waveguide antenna at $0.975f_0$, $f_0$, and $1.025f_0$ for different plasma frequency values. As expected, it confirms that the beam steering mechanism is achievable by increasing plasma frequencies. At $0.975f_0$, beam steering is clearly observed as plasma frequency increases, with stable main lobe formation and moderate phase sensitivity. At $f_0$, the metasurface exhibits its most optimal behavior: monotonic beam deflection, well-defined directivity, and efficient aperture utilization. At $1.025f_0$, steering remains effective, but increased plasma dispersion and electrical length variation introduce slight beam broadening, higher side-lobe levels, and mild gain reduction.

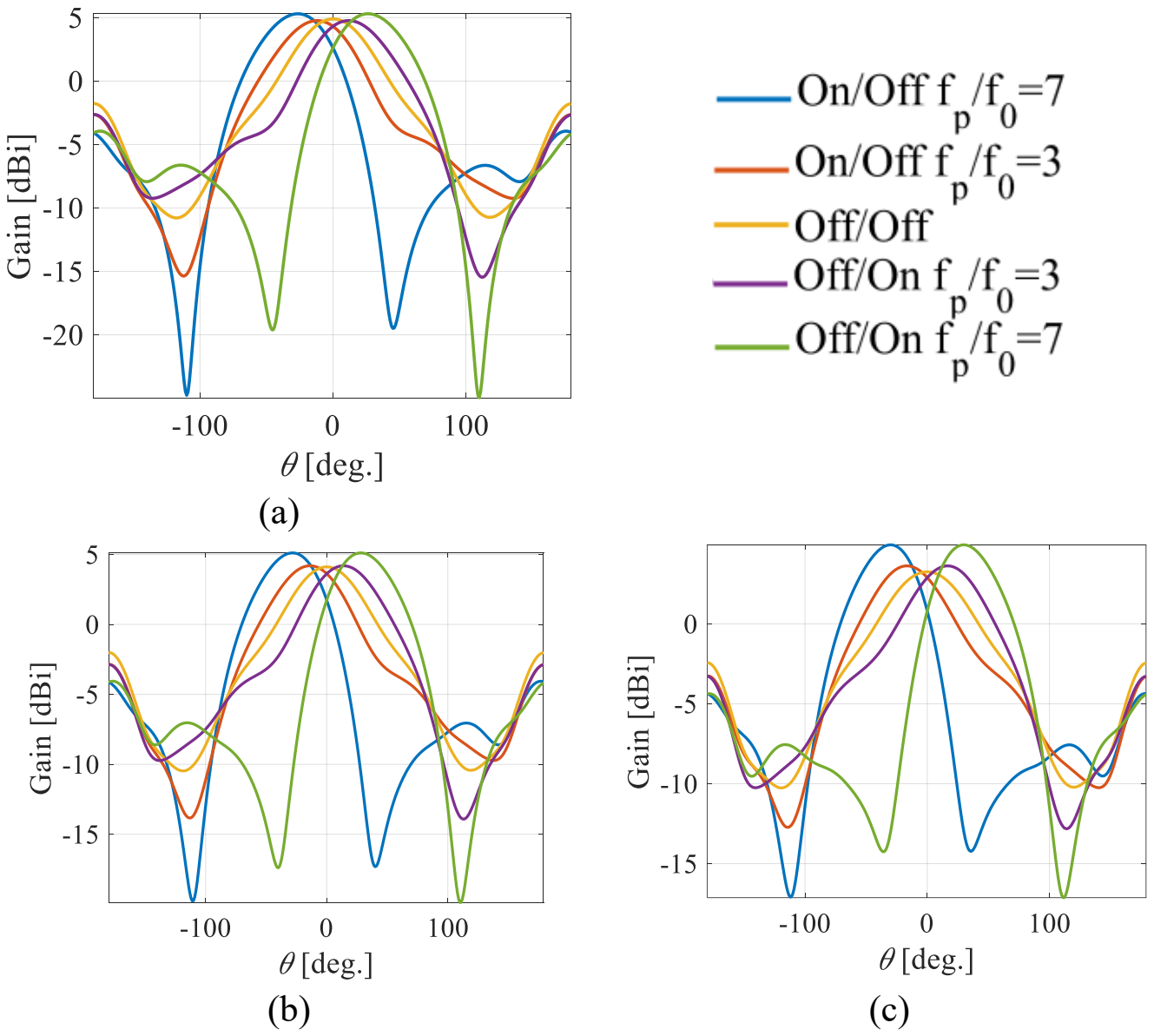

Fig. 6. The simulation results of the radiation patterns of the designed structure at selected operating frequencies for various plasma frequency values: (a) $f/f_0$=0.975; (b) $f/f_0$=1; (c) $f/f_0$=1.025.

## *C. Sensitivity Analysis*

So far, we have considered fixed-loss conditions for the plasma tubes. One of the most important parameters affecting the performance of a plasma-based metasurface is the plasma loss, which is related to the gas pressure [25]. Increasing the gas pressure increases the neutral-gas density and, consequently, the electron-neutral collision frequency. The increased neutral-gas density can also affect the ionization balance and, consequently, the electron density attainable under a given excitation condition, potentially partially compensating for the increased collisional losses. At the same time, the higher collision frequency increases collisional damping and electromagnetic loss. Thus, the overall effect of gas pressure on the plasma state results from the competing effects of increased neutral density and increased collisional damping. In the present analysis, the plasma frequency is treated as a prescribed parameter, while the effect of gas pressure is incorporated primarily through its influence on the collision frequency. Therefore, the results presented below characterize the loss-related impact of increasing pressure for a fixed plasma frequency, rather than the complete pressure-dependent discharge kinetics.

To evaluate the sensitivity of the designed metasurface against plasma losses, the variations of the phase difference between two tubes and refraction direction as a function of gas pressure (in Torr) and plasma frequency at center frequency are depicted in Fig. 7. This figure. analyzes how plasma loss (controlled through gas pressure) affects phase contrast and beam steering at center frequency. According to the Drude model, higher collision frequency increases the imaginary part of permittivity and reduces the magnitude of the negative real part.

Fig. 7(a) shows that the phase difference between the excited and unexcited tubes decreases as gas pressure increases. For a fixed plasma frequency, larger collision frequency reduces the effective propagation constant contrast between the two tubes. Since the transmission phase delay through each tube depends on its complex refractive index, increased collisional damping suppresses phase accumulation. Consequently, the transverse phase gradient $\mathrm{d}\varphi/\mathrm{d}x$ weakens.

Fig. 7(b) shows the corresponding reduction in refraction angle. From the generalized Snell relation, beam steering is directly proportional to the phase gradient. Therefore, increasing pressure reduces steering capability. The surface transitions from a strongly phase-gradient regime (low loss) toward a weakly perturbative transmissive layer (high loss). The main outcome of this analysis is that the steering performance is highly sensitive to collisional damping, not only plasma frequency.

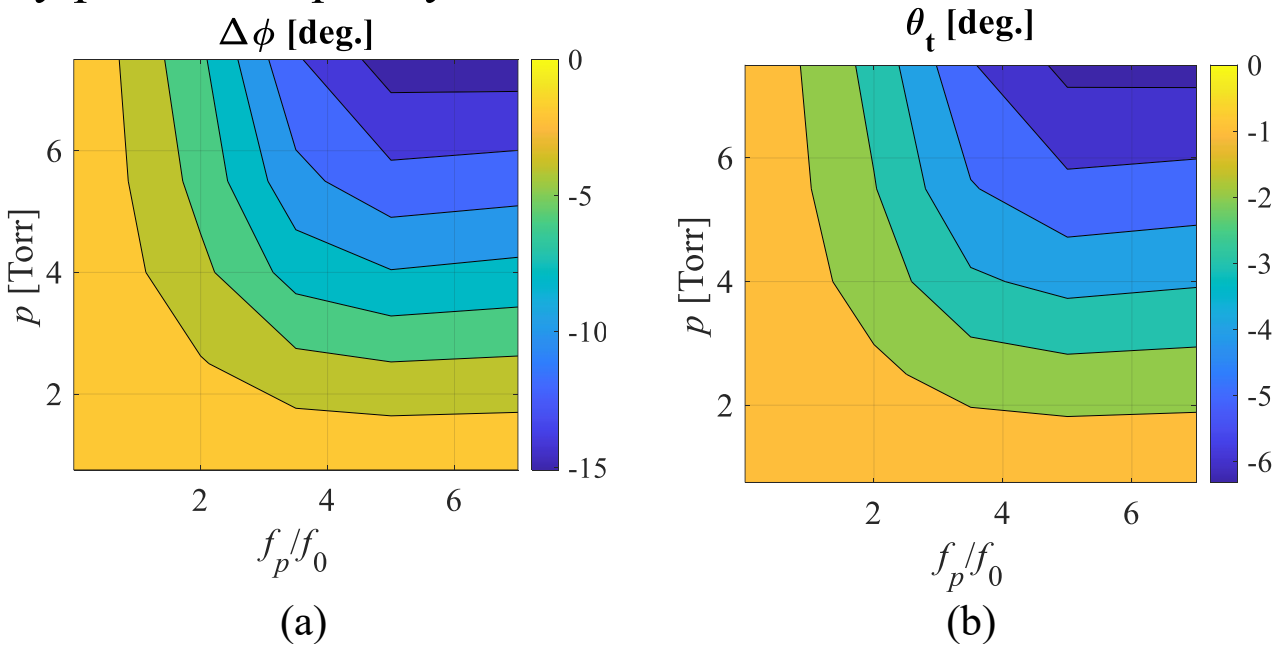

Fig. 7. (a) Variation of the phase difference between two tubes (in degrees) versus gas pressure and plasma frequency. (b) Refraction direction in degrees.

Fig. 8 evaluates the full metasurface response versus frequency for different gas pressures at a fixed plasma frequency of $7f_0$. As plasma loss increases, reflection coefficient ($S_{11}$) degrades. Higher collision frequency increases absorption and modifies effective impedance. Since the metasurface impedance depends on both real and imaginary parts of permittivity, increased damping perturbs matching conditions. Although reflection remains below -10 dB, matching bandwidth shrinks and frequency sensitivity increases at higher pressures. This confirms that plasma loss affects impedance, not only phase.

According to Fig. 8(b), at a fixed plasma frequency $f_p = 7f_0$, increasing the gas pressure from 0.75 Torr to 7.5 Torr reduces the peak beam-steering angle from approximately 43° to 32°, corresponding to a reduction of about 11°. Over the same pressure range, the peak gain decreases from approximately 6.5 dBi to 6.1 dBi, i.e., by about 0.4 dB. These results quantitatively confirm the degradation in steering capability and radiation performance associated with increased collisional damping.

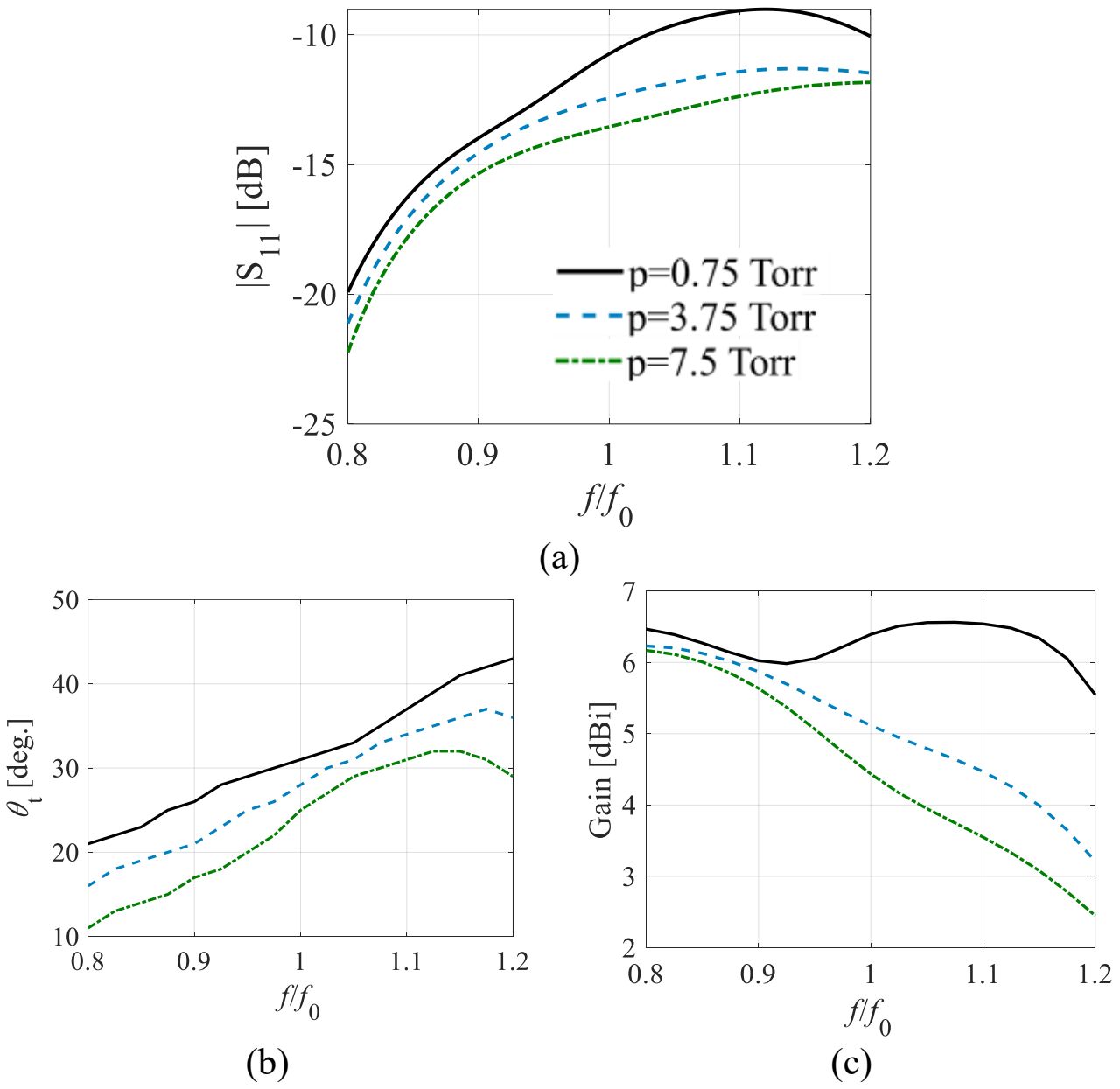

Fig. 8. Sensitivity analysis of the reconfigurable plasma-based metasurface as a function of frequency for various plasma losses: (a) reflection coefficient ($S_{11}$): (b) beam direction: (c) gain.

To further quantify the influence of plasma parameters on antenna performance, the simulated radiation efficiency is presented in Fig. 9 as a function of normalized plasma frequency and gas pressure. The horizontal axis represents the normalized plasma frequency ($f_p/f_0$), while the vertical axis represents the gas pressure in Torr. The color scale indicates the radiation efficiency in percent. The simulated radiation efficiency varies from approximately 78% to 93% over the investigated range, with the highest efficiency occurring around $p$=0.75 Torr. The results provide a direct quantitative representation of the efficiency variation associated with changes in the plasma state and gas pressure. In general, increasing the plasma frequency modifies the electromagnetic response of the plasma-loaded aperture, while increasing gas pressure enhances electron-neutral collisional damping and consequently increases dissipative losses. The relatively high radiation efficiency maintained over the investigated parameter range also indicates a certain robustness to plasma-induced losses. This behavior is consistent with the non-resonant nature of the proposed phase-gradient mechanism, whose operation does not rely on a high-Q electromagnetic resonance and is therefore less sensitive to loss-induced resonance degradation

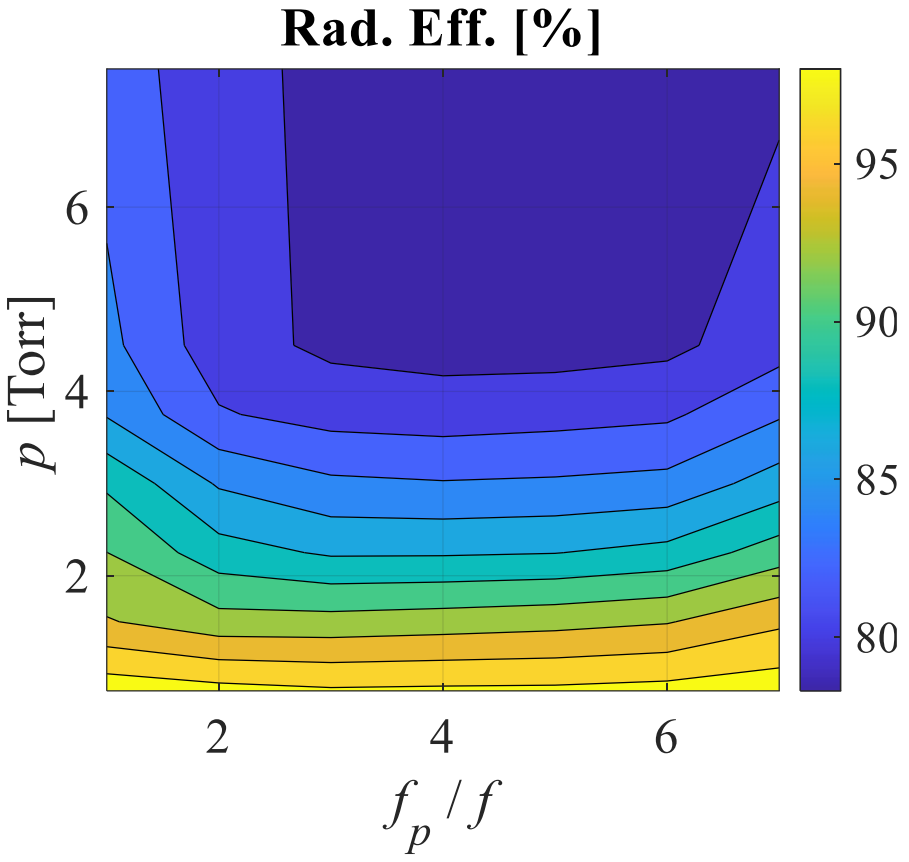

Fig. 9. Simulated radiation efficiency as a function of normalized plasma frequency and gas pressure.

## *D. Measurement Results*

Fig. 10(a) shows photograph of the fabricated antenna prototype used for the experimental characterization. The fabricated antenna prototype was characterized by mounting it on a rotating platform and measuring its radiation characteristics using a microwave measurement probe. Microwave absorbers were placed around the nearby metallic parts of the measurement arrangement to reduce unwanted scattering from the measurement fixtures. It should be noted that the measurements were not performed in a fully anechoic chamber. However, owing to the relatively high operating frequency and the distance between the antenna and the surrounding room walls, significant reflections from the walls are not expected to substantially affect the measured radiation characteristics.

As a confirmation, before characterizing the plasma-loaded antenna, the bare open-ended horn antenna was characterized under the same measurement conditions, without the plasma tubes. Radiation measurements were performed for different antenna pointing directions and compared with the simulation results. The measured radiation characteristics were consistent with the expected antenna performance, with no significant anomalous variations attributable to the surrounding environment. Moreover, prior to the measurements, the measurement system was calibrated at the selected reference plane to account for the effects of the measurement cables and connectors. The calibration was maintained for all measurements to ensure consistent comparison between the different plasma excitation states.

To excite the plasma tubes, two metal electrodes are placed at the two ends of each tube. By applying a high voltage, the gas inside the tubes is ionized and, after that, the level of ionization is changed through a current-controlled generator.

For the radiation-pattern and gain measurements, the same measurement geometry and alignment were maintained for all excitation conditions.

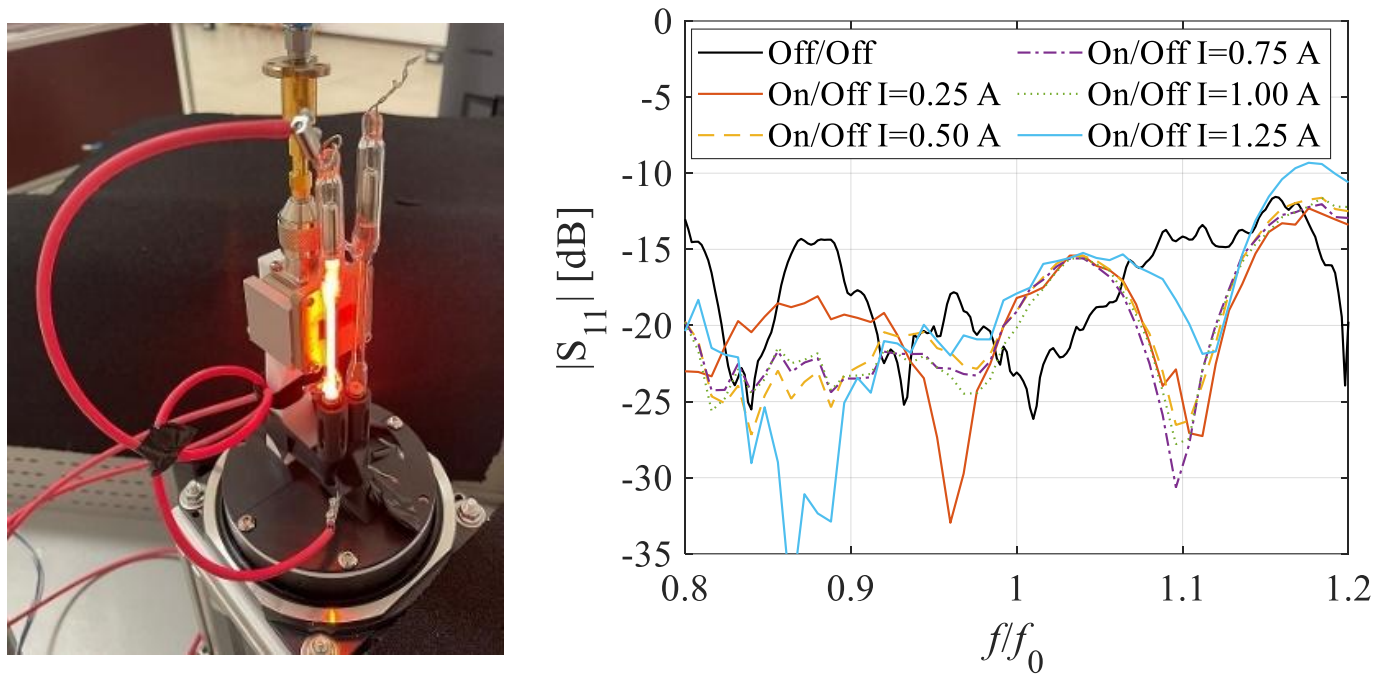

(a) (b)

Fig. 10. (a) Photograph of the fabricated antenna prototype used for the experimental characterization. (b) Measured reflection coefficients ($S_{11}$) for the OFF/OFF and ON/OFF cases for different excitation currents.

During the measurements, three cases are considered. In the first case, both plasma tubes are turned off; this is referred to as the OFF/OFF case. In the second and third cases, only one of the two tubes is excited. Depending on which tube is excited, the configurations are defined as OFF/ON and ON/OFF cases. Due to the symmetry of the structure, the measurement results for the second and third cases are expected to be mirror-symmetric in angle.

Fig. 10(b) shows the measured reflection coefficients ($S_{11}$) for the OFF/OFF and ON/OFF cases under different excitation currents. As observed, in all cases the reflection coefficients are lower than -10 dB, indicating good impedance matching between the proposed metasurface-loaded waveguide aperture and free space, as predicted by the simulation results.

The excitation-current levels used in the antenna measurements were selected on the basis of the plasma-tube characterization reported in our previous work [30], where the relationship between excitation current and plasma parameters was experimentally investigated using a waveguide-based retrieval procedure based on measured scattering parameters and full-wave simulations. In the present antenna configuration, the excitation current is directly controlled, whereas the plasma frequency is not independently measured. Accordingly, for excitation currents of 0.25, 0.50, 0.75, 1.00, and 1.25 A, the corresponding plasma frequencies are estimated to be approximately 15, 40, 50, 58, and 65 GHz, respectively. These values should therefore be regarded as reference values inferred from the previous characterization rather than as an in-situ calibration. For the experimental plasma tubes, the gas pressure was approximately 5 mbar, and the electron-neutral collision frequency was calculated as $2\pi \times 3.5 \times 10^9 \times p_0$, where $p_0$ denotes the gas pressure in mBar. Because the fabricated antenna was characterized as a complete radiating structure, the present measurements do not provide direct access to the complex transmission coefficient of each individual plasma tube and therefore do not allow the corresponding transmission phase to be independently extracted for each excitation-current level. The simulated phase response is instead related to the experimentally observed antenna-level behavior through the measured beam directions and radiation patterns, which are consistent with the proposed phase-gradient mechanism. A direct measured-versus-simulated transmission-phase comparison would require a dedicated two-port characterization of the plasma element.

Fig. 11(a) and Fig. 11(b) present the measured beam direction and gain for the OFF/OFF case as a function of frequency. It can be observed that when both tubes are turned off, the antenna consistently produces a broadside radiation pattern across the entire measured frequency range. Even with variations in frequency, no beam steering is achieved, which confirms that the structure remains electrically symmetric in this configuration.

As anticipated from the simulation results, the measured gain varies between 8 and 10 dBi over the operating band. This variation is mainly attributed to frequency-dependent changes in the antenna’s radiation characteristics. In particular, as the frequency increases, a gradual reduction in the measured gain is observed. This decrease can be explained by the reduced transmission efficiency at higher frequencies, which may result from increased material losses and impedance mismatch (see Fig. 10(b)). Additionally, the effective aperture directivity slightly degrades at higher frequencies, further contributing to the overall gain reduction.

The gain values reported in this work correspond to the absolute antenna gain. The realized gain was also evaluated for the investigated plasma states and differs from the corresponding gain by less than 0.2 dB over the considered frequency range. Because the two sets of curves substantially overlap, only the gain curves are shown to preserve figure readability. Accordingly, the measured antenna gain remains approximately 8-10 dBi over the principal operating band.

Fig. 12(a) and Fig. 12(b) present the measured beam direction and gain for the ON/OFF case as a function of frequency for different values of the excitation currents. Due to the symmetry of the structure, the measured results for the OFF/ON case are not reported here. As expected from the simulation results, increasing the excitation currents shifts the beam-steering angle toward higher values. This behavior is caused by variations in plasma permittivity, which produce different phase shifts through the tubes. The variation of the steered angle with respect to frequency and excitation current is nonlinear because plasma permittivity is a nonlinear function of both frequency and excitation current. Nevertheless, these results confirm that beam steering is effectively controlled by tuning the excitation currents. Higher excitation currents generally lead to larger steering angles.

Because plasma behaves as a lossy dispersive medium, increasing the excitation currents enhances conductor-like phase control but, as discussed before, can also increase collisional losses and internal attenuation. As a result, the gain does not vary monotonically. Some excitation current levels improve constructive interference and increase the gain, while others reduce it due to higher losses or unfavorable field distributions. Overall, a trade-off between beam steering tunability and radiation efficiency exists, indicating that the excitation currents must be jointly optimized to achieve the desired steering performance and gain.

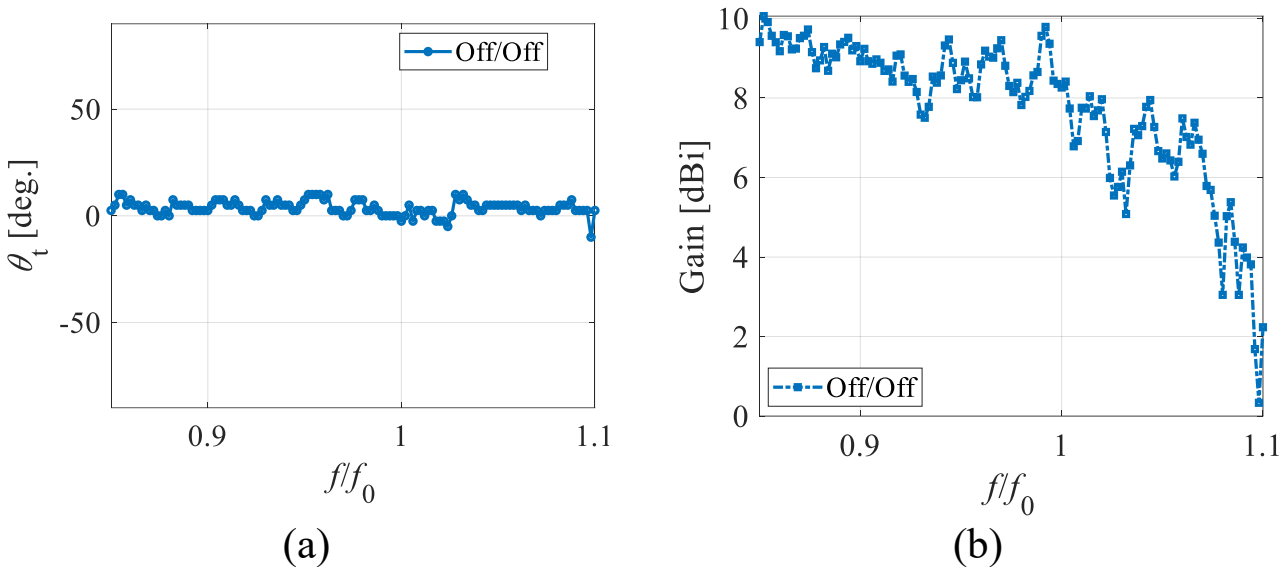

Fig. 11. Measurement results for the OFF/OFF case. (a) main lobe direction. (b) measured gain in dBi.

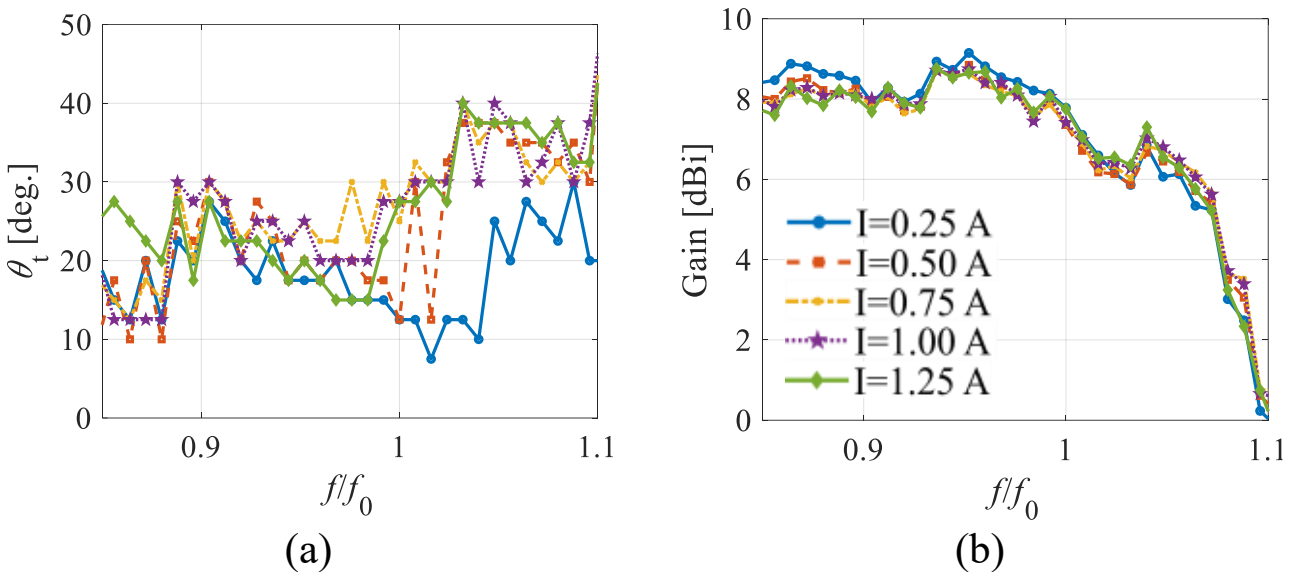

Fig. 12. Measured results for the ON/OFF case of the fabricated structure: (a) main lobe direction; (b) measured gain in dBi.

Fig. 13 compares the measured radiation patterns for both steering directions at the same operating frequencies, namely $0.968f_0$, $f_0$, and $1.024f_0$. For each of these frequencies, the OFF/OFF, ON/OFF, and OFF/ON radiation patterns are reported together, allowing a direct comparison of the two opposite steering directions under identical frequency conditions. When both tubes are non-ionized (OFF/OFF), the aperture remains electromagnetically symmetric and the main beam is directed toward broadside. Bidirectional steering is obtained by selectively ionizing either of the two plasma tubes: the ON/OFF state produces a transverse phase gradient with one sign, whereas reversing the excitation state to OFF/ON reverses the phase-gradient sign and consequently the beam-deflection direction. Thus, the steering direction is selected by choosing which tube is ionized, while the steering magnitude is tuned by varying the excitation current of the active tube.

As excitation current increases, the electron density in the ionized tube increases, raising the effective plasma frequency and modifying the complex permittivity according to the Drude dispersion relation. This increases the propagation constant contrast between the excited and unexcited tubes, thereby increasing the accumulated transmission phase difference. Consequently, the measured radiation patterns show progressive beam deflection with higher current levels. The angular variation with respect to excitation current is nonlinear, consistent with the dependence of plasma permittivity on electron density discussed previously.

Experimentally, the main-lobe direction of the ON/OFF configuration varies with frequency and excitation current, reaching steering angles of approximately $+40^\circ$ within the investigated range. Owing to the structural symmetry, the corresponding OFF/ON configuration provides steering in the opposite direction, resulting in an overall measured bidirectional steering range of approximately $-40^\circ$ to $+40^\circ$, or about $80^\circ$ in total angular span. The measured antenna gain remains approximately 8-10 dBi over the principal operating band, although a reduction in gain is observed at the frequency and excitation conditions associated with the largest steering angles. This behavior reflects the trade-off between increasing phase tunability and the accompanying plasma losses and impedance variations.

Frequency-dependent behavior is also evident. Around the center frequency, the steering response is most stable and monotonic, indicating optimal phase compensation and aperture utilization near the design frequency. At $0.968f_0$ and $1.024f_0$, dispersion effects alter the electrical length and absorbing characteristics of the plasma medium. At the higher frequency ($1.024f_0$), increased dispersive sensitivity and collisional losses lead to slight beam broadening and reduced peak gain. This confirms the tradeoff between phase tunability and radiation efficiency: stronger plasma excitation improves steering capability but may degrade gain due to increased absorption and mismatch.

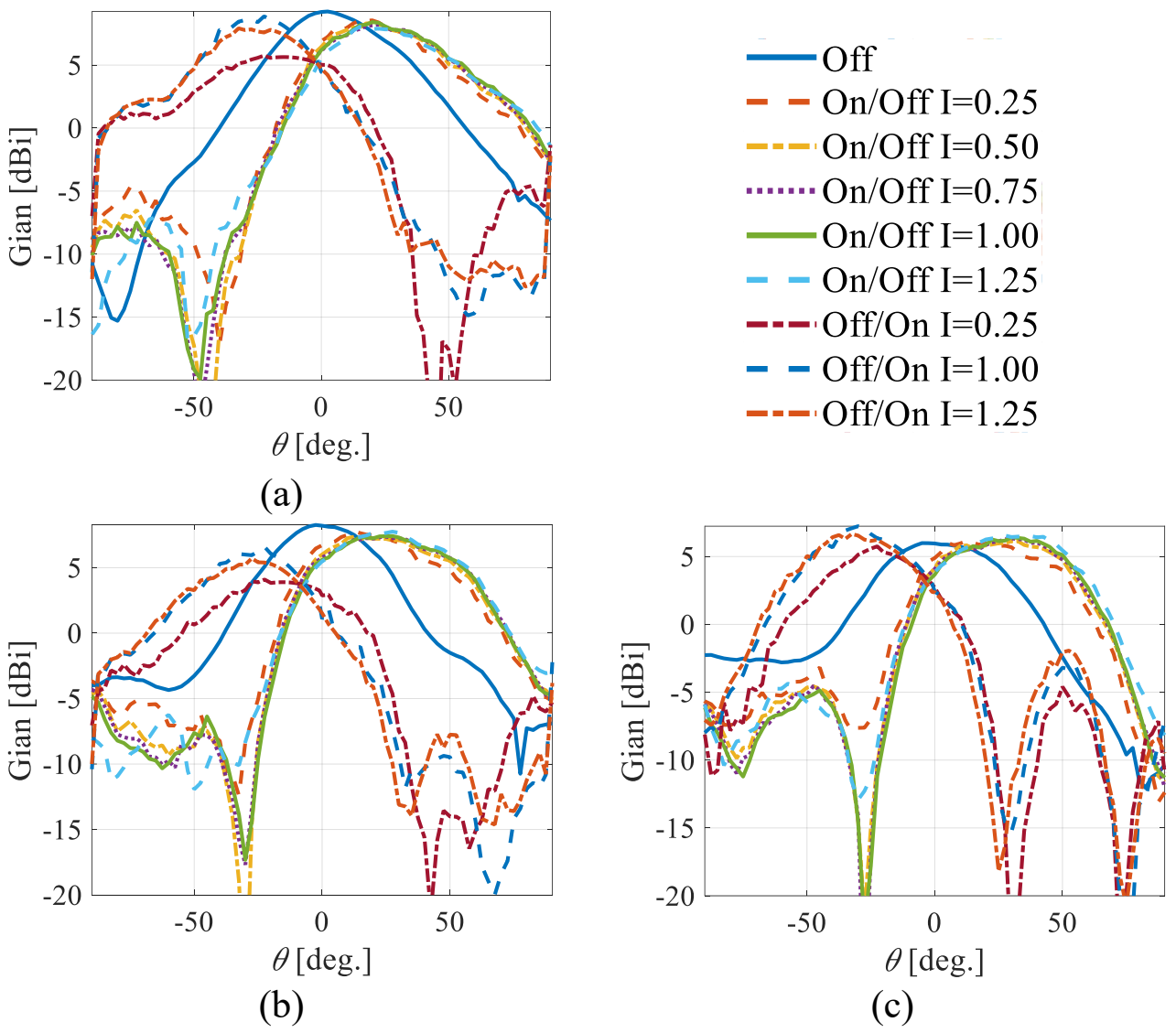

Fig. 13. Measured radiation patterns for different excitation-current levels and plasma states at (a) f/f0=0.968, (b) f/f0=1, and (c) f/f0=1.024. The OFF/OFF, ON/OFF, and OFF/ON configurations demonstrate broadside radiation and opposite beam-steering directions, respectively.

The above measurements characterize the steady-state response of the plasma metasurface, while the transient ignition and extinction dynamics were not investigated. Plasma-based antennas can exhibit reconfiguration times on the microsecond scale, depending on the discharge regime and excitation conditions [36]. A dedicated time-domain characterization of the present prototype will be considered in future work.

We conclude this Section by noting that plasma-based reconfiguration demonstrated here should not be regarded as a direct replacement for semiconductor-based tunable metasurfaces, but rather as a complementary approach addressing different application requirements. The performance of reconfigurable antennas strongly depends on the specific architecture, feeding configuration, aperture size, operating frequency, and tuning mechanism, making direct quantitative comparisons across substantially different implementations of limited significance. While semiconductor technologies provide mature and compact electronic control, plasma tuning enables reconfiguration through modification of the material state without embedded semiconductor junctions and may therefore be attractive in scenarios where such a tuning mechanism and potential high-power compatibility are of interest.

## IV. Conclusion

In conclusion, a two-element plasma phase-gradient aperture integrated with an open-ended waveguide was designed, fabricated, and experimentally validated as a proof-of-concept reconfigurable antenna. Beam steering is obtained through control of the plasma state, which modifies the transmission-phase gradient while maintaining a fixed antenna geometry.

The fabricated WR-90-fed prototype demonstrated stable impedance matching, bidirectional beam steering around the center frequency through selective tube excitation, and measured gains between 8–10 dBi. In particular, switching between the ON/OFF and OFF/ON plasma states reverses the steering direction while maintaining the same physical antenna geometry, highlighting the flexibility of plasma-state-based reconfiguration. Sensitivity analysis revealed that plasma loss, governed by gas pressure and collision frequency, significantly impacts phase gradient strength, steering range, and radiation efficiency. While higher plasma frequency enhances phase tunability, increased collisional damping reduces effective refractive index contrast and gain, highlighting a fundamental tunability-efficiency trade-off.

Overall, the study demonstrates that plasma-frequency modulation provides a continuously adjustable and high-power-compatible mechanism for dynamic beam steering while maintaining a fixed antenna geometry. The proposed plasma-based platform has the potential to be extended to larger apertures and more complex configurations. However, scaling beyond the present two-tube prototype would introduce additional engineering challenges, including power distribution and biasing of multiple plasma tubes, mutual electromagnetic coupling, and reliable coordination of the ignition and extinction processes. Therefore, the scalability of the complete antenna platform requires dedicated analysis and experimental validation.

Possible future developments include larger multi-element configurations for more advanced beamforming and beam-steering functionalities, with potential applications in reconfigurable intelligent surfaces, emerging wireless communication systems, and adaptive radar platforms. These extensions will require dedicated investigation of multi-element coupling, control-network scalability, plasma-state synchronization, and transient dynamics.